\documentclass[letterpaper,journal]{IEEEtran}
\usepackage{algorithmic}
\usepackage{array}
\usepackage[caption=false,font=normalsize,labelfont=sf,textfont=sf]{subfig}
\usepackage{caption}
\usepackage{textcomp}
\usepackage{stfloats}
\usepackage{url}
\usepackage{verbatim}
\usepackage{graphicx}
\usepackage{cite}

\usepackage{microtype}
\usepackage{amsmath,amssymb,amsfonts}
\usepackage{amsthm}
\newtheorem{lemma}{Lemma}
\newtheorem{theorem}{Theorem}

\usepackage[dvipsnames]{xcolor}
\usepackage[ruled,vlined]{algorithm2e}

\begin{document}

\title{Auto-BiRQ: Automatic Self-Label Selection Bilevel Random Quantization for Speech SSL}

\author{Liuyuan Jiang$^\star$, Xiaodong Cui$^\dagger$, Brian Kingsbury$^\dagger$, Tianyi Chen$^\ddagger$, Lisha Chen$^\star$\\
$^\star$University of Rochester~~~ $^\dagger$IBM T.\,J.\ Watson Research Center, IBM Research~~~ $^\ddagger$Cornell University, Cornell Tech
\thanks{A preliminary version appeared at ICASSP 2026~\cite{jiang2026birq}. This version adds automatic labeling-layer selection (Auto-BiRQ), its $\epsilon$-optimality analysis, and experiments on 137M--275M Conformers. The first author conducted this work as a visiting student at IBM Research through the RPI--IBM Future of Computing Research Collaboration. Supported by NSF Projects 2401297 and 2412486, and by IBM through the IBM--Rensselaer Future of Computing Research Collaboration. Corresponding authors: Liuyuan Jiang (ljiang24@ur.rochester.edu) and Xiaodong Cui (cuix@us.ibm.com).} }

\markboth{Preprint}%
{Jiang \MakeLowercase{\textit{et al.}}: Auto-BiRQ: Automatic Self-Label Selection for Speech SSL}

\maketitle

\begin{abstract}
Speech is a rich signal, and labeled audio--text pairs are costly to obtain, making self-supervised learning essential for scalable speech representation learning.
A core challenge is generating pseudo-labels that are both informative and efficient: HuBERT-style targets improve downstream performance but rely on external encoders and multi-stage pipelines, while BEST-RQ achieves simplicity at the cost of weaker labels.
We propose BiRQ, a bilevel self-supervised learning framework that reuses part of the encoder to generate pseudo-labels. Intermediate representations are discretized by a random-projection quantizer to produce enhanced labels, while anchoring labels to the raw input stabilizes training.
Training is cast as a first-order bilevel problem solved end-to-end with differentiable Gumbel-softmax targets, so the pipeline needs no external label encoder and reduces memory cost.
Building on BiRQ, we propose Auto-BiRQ, which learns the labeling layer jointly with the encoder. The best layer shifts across architectures and datasets.
We relax nested layer selection into a single softmax-weighted objective trained by the same single-loop solver and prove that its solution is $\epsilon$-optimal for the original selection problem and concentrates on one layer.
On the 960-hour LibriSpeech, 150-hour AMI, and 5,000-hour YODAS benchmarks, BiRQ improves over BEST-RQ on 137M, 155M, and 275M Conformers, while Auto-BiRQ learns a selection that concentrates on a single layer and matches BiRQ's performance.
\end{abstract}

\noindent\textbf{EDICS:} SL-ENH-LEAR, SL-REC-SMOD, SL-REC-ALGS.

\section{Introduction}

Large language models (LLMs) have shown remarkable effectiveness, enabled by abundant discrete text data~\cite{devlin2019bert}. In contrast, speech is continuous, and labeled audio–text pairs are scarce, making supervised automatic speech recognition (ASR) training challenging. Self-supervised learning (SSL) addresses this by discretizing signals into pseudo-labels (PLs) and training models to capture hierarchical information from low-level acoustics to higher-level lexical and semantic knowledge~\cite{baevski2020wav2vec,hsu2021hubert,chiu2022self}. These pretrained models can then be fine-tuned on downstream tasks like ASR with limited data, and their discrete representations can be aligned with text tokens via lightweight modules such as Q-formers for integration with LLMs~\cite{li2023blip}.

\begin{figure*}[t]
\centering
\begin{minipage}[t]{0.39\textwidth}
  \centering
  \includegraphics[height=5cm]{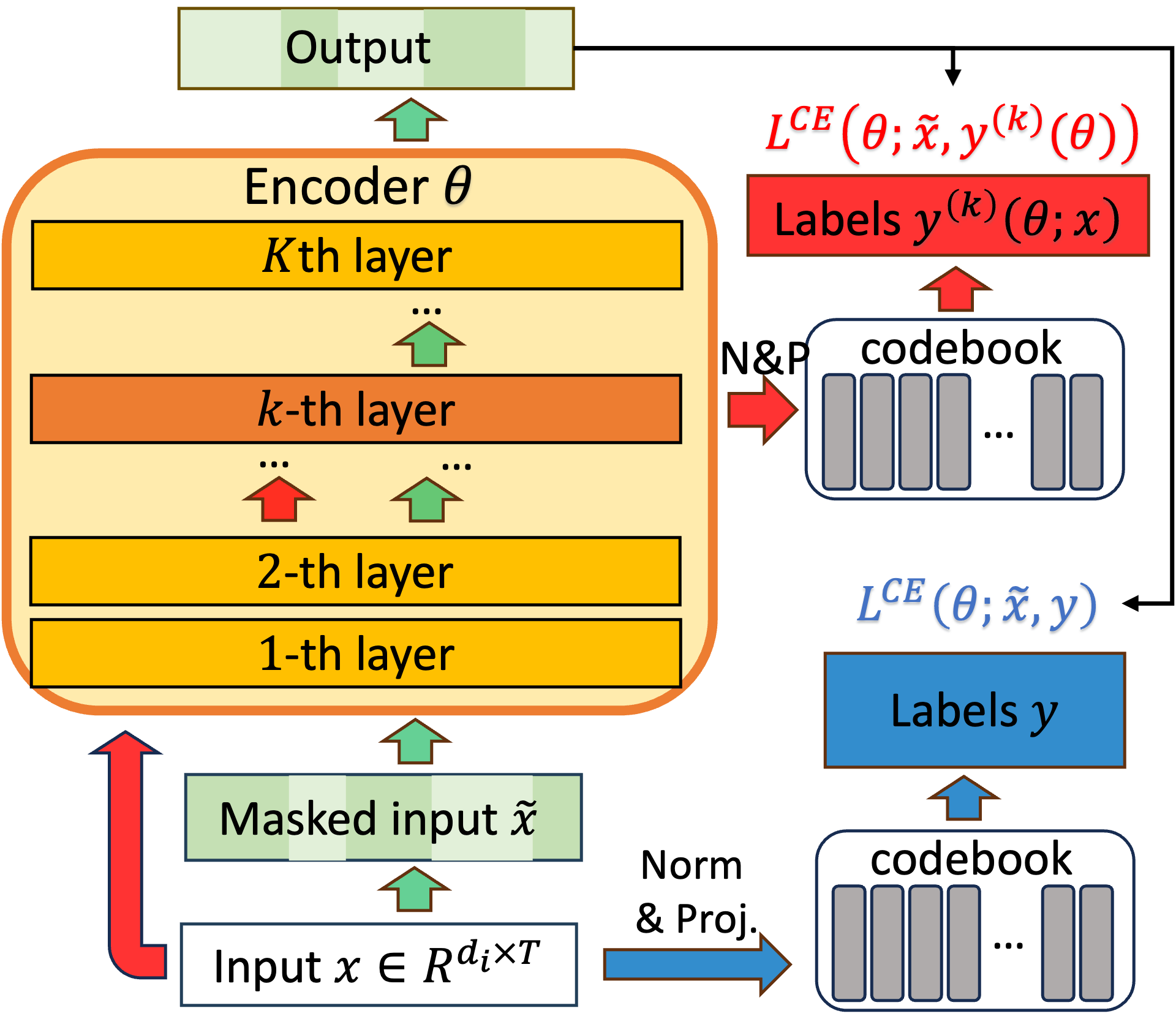}
    \captionof{figure}{Overview of BiRQ (Algorithm~\ref{alg:birq}): a bilevel SSL framework with fixed labeling layer $k$. The encoder $\theta$ takes masked input $\tilde{x}$ (\textcolor{SeaGreen}{green}). The first $k$ layers are projected and quantized to produce enhanced labels $y^{(k)}(\theta;x)$ (\textcolor{red}{red}), while raw input $x$ is separately quantized to produce anchoring labels $y(x)$ (\textcolor{blue}{blue}). The two objectives are combined through the penalty-based bilevel objective~\eqref{eq: penalty BLO}.}
  \label{fig:Self-Conditioned BEST-RQ}
\end{minipage}
\hfill
\begin{minipage}[t]{0.59\textwidth}
  \centering
  \includegraphics[height=5cm]{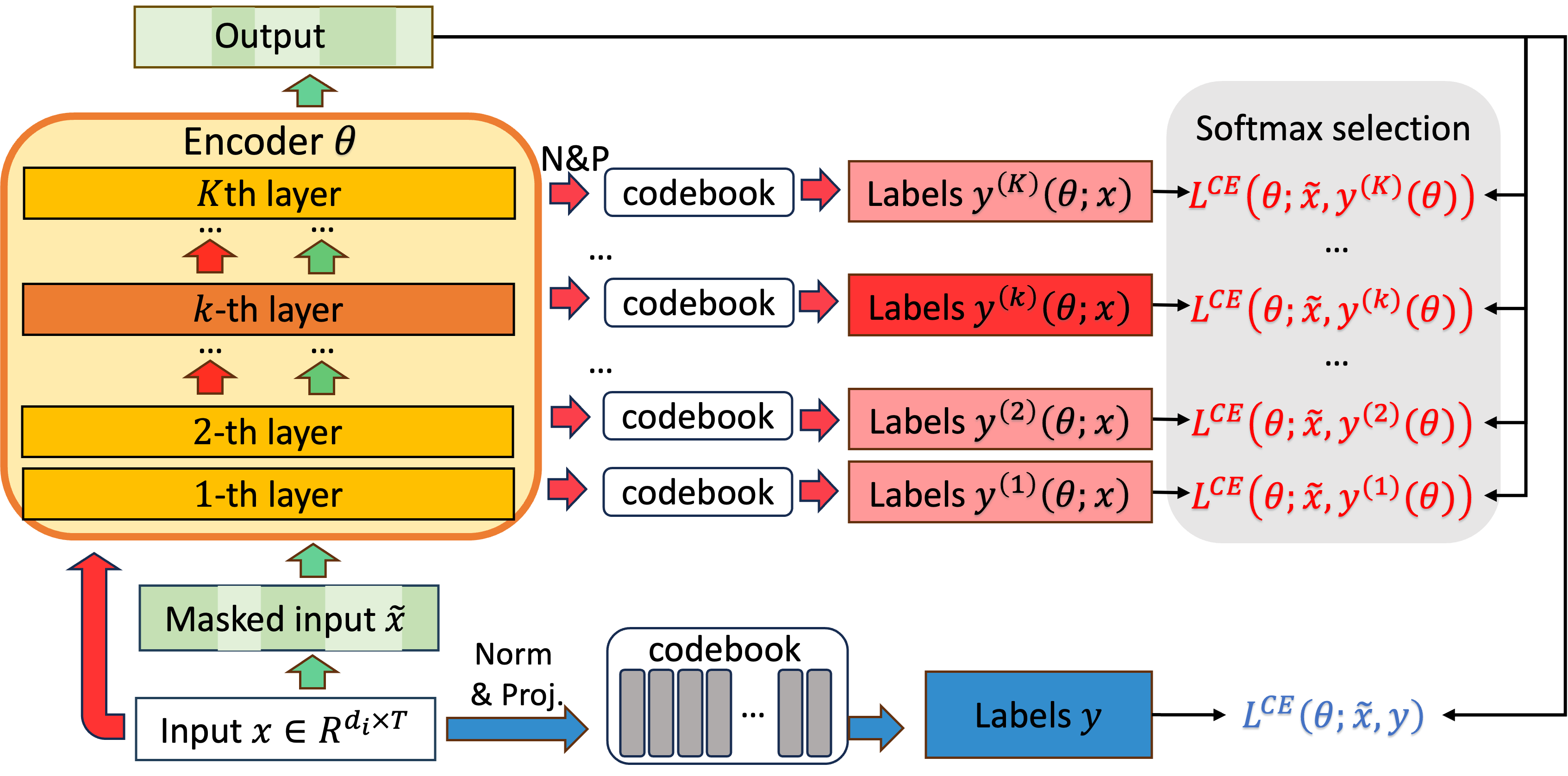}
  \captionof{figure}{Overview of Auto-BiRQ (Algorithm~\ref{alg: auto birq}): extension of Fig.~\ref{fig:Self-Conditioned BEST-RQ} to automatic layer selection. Every candidate layer in the set $\mathcal{K}=\{1,2,\cdots,K\}$ feeds its own projection head (\textcolor{red}{red}), producing per-layer enhanced labels $y^{(k)}(\theta)$ and cross-entropy losses. A learnable softmax weighting $\sigma(a)$ over $\mathcal{K}$, trained jointly with $\theta$ by the same single-loop solver~\eqref{eq: auto penalty}, replaces the fixed $k$ of Fig.~\ref{fig:Self-Conditioned BEST-RQ}. The anchoring path (\textcolor{blue}{blue}) is unchanged. Setting $\mathcal{K}=\{k\}$ recovers fixed-layer BiRQ exactly.}
  \label{fig: auto sel arch}
\end{minipage}
\end{figure*}

Existing SSL approaches for speech typically involve two key components: (1) generation of PLs and (2) representation learning with a masked prediction paradigm~\cite{devlin2019bert}.
For (1), the method used strongly affects performance, but often comes with efficiency tradeoffs.
For instance, wav2vec 2.0~\cite{baevski2020wav2vec} uses a multi-layer convolutional encoder and a product quantizer to discretize latent representations. HuBERT~\cite{hsu2021hubert} applies a separate acoustic unit discovery module (e.g., $k$-means clustering) to iteratively refine pseudo-labels from learned representations. 
More recent work in computer vision with joint embedding methods~\cite{assran2023self} similarly depends on complex label encoders. 
For (2), the choice of model architecture for representation learning is crucial for downstream task performance. Recent advances in ASR encoders, such as the Conformer~\cite{gulati2020conformer}, have demonstrated strong recognition accuracy, yet they are not inherently equipped with modules for pseudo-label generation, making them less directly compatible with methods like wav2vec 2.0~\cite{baevski2020wav2vec} and HuBERT~\cite{hsu2021hubert}. 
More recently, data2vec~\cite{baevski2022data2vec} generalizes this approach to a unified SSL framework across modalities but similarly requires an exponential moving average (EMA) teacher model, increasing pretraining memory.

A more recent work, BEST-RQ~\cite{chiu2022self}, demonstrates strong performance on ASR benchmarks. It achieves efficiency in pseudo-label generation via a random quantizer and combines well with strong encoder architectures such as the Conformer~\cite{gulati2020conformer}, which underpins many state-of-the-art ASR systems. However, insights from other SSL baselines show that the quality of pseudo-labels significantly impacts performance. For instance, HuBERT~\cite{hsu2021hubert} demonstrates that using a powerful label encoder and a multi-stage training process, which refines targets from the model's learned representations, can lead to substantial performance improvements.

Building on these insights, we improve upon BEST-RQ~\cite{chiu2022self} by integrating iterative target refinement~\cite{xu2020iterative,hsu2021hubert} while preserving end-to-end learning and computational and memory efficiency. This yields \textbf{Bi}level self-labeling \textbf{R}andom \textbf{Q}uantization (BiRQ), illustrated in Fig.~\ref{fig:Self-Conditioned BEST-RQ}.
Given a multi-layer acoustic encoder and an unmasked speech input, BiRQ reuses part of the encoder itself as a label encoder: an intermediate representation is discretized by a random-projection quantizer to form an \emph{enhanced label}, and the encoder is trained under the mask-and-predict paradigm to reconstruct randomly masked regions using these labels.
An additional random quantizer produces an \emph{anchoring label} directly from the raw input and stabilizes training. The two objectives follow a simple bilevel optimization (BLO) principle, with the same parameter at both levels: the encoder learns from enhanced labels (upper-level) while staying near-optimal on the anchoring labels (lower-level). A conference version of fixed-layer BiRQ appeared at ICASSP 2026~\cite{jiang2026birq}. This paper adds automatic selection of the labeling layer and its analysis (Section~\ref{sec: BiRQ Method}).
A penalty-based single-loop first-order solver makes this practical at scale: the algorithm uses one loop, first-order gradients only, and reuses the encoder prefix as the labeler. The random-projection quantizer keeps labeling lightweight, and differentiable Gumbel-softmax targets enable fully end-to-end training.

Fixed-layer BiRQ requires choosing the labeling depth $k$. Different layers encode acoustic-to-lexical information at different granularities~\cite{pasad2021layer}, and the most informative layer shifts with encoder depth and corpus (Section~\ref{sec: experiments}). We therefore extend BiRQ to \textbf{Auto-BiRQ} (Fig.~\ref{fig: auto sel arch}), which replaces the discrete choice of $k$ by a softmax-weighted mixture over candidate layers, trained jointly with the encoder by the same single-loop solver. We prove that a minimizer of this relaxation is $\epsilon$-optimal for the original nested selection problem and that the weights concentrate on a single layer (Theorem~\ref{prop: soft selection}).

\noindent\textbf{Contributions.} Our main results are summarized as follows.
\begin{enumerate}
\item \textbf{Self-labeling bilevel framework.} We introduce BiRQ by formulating speech SSL as a bilevel problem in which the encoder generates its own differentiable enhanced labels (upper-level) while staying near-optimal on raw-input anchoring labels (lower-level), reusing part of the model as its own label encoder (Section~\ref{sec: BiRQ Method}).
\item \textbf{Automatic layer selection.} We pose self-labeling layer choice as a selection problem nested in the bilevel objective and collapse this three-level structure into a softmax-weighted objective, solved by the \emph{same} single-loop solver as C1 at negligible cost, so Auto-BiRQ selects its labeling layer jointly with training (Section~\ref{sec: auto layer selection}).
\item \textbf{Theory.} Building on the penalty equivalence for the inner bilevel problem (Lemma~\ref{lemma: equivalence of penalty BLO}), we prove that a minimizer of our single-loop objective is an $\epsilon$-optimal solution of the original three-level selection problem and, by the extreme point theorem on the candidate simplex, selects a single layer at optimality (Theorem~\ref{prop: soft selection}).
\item \textbf{Experiments.} Across 137M, 155M, and 275M Conformers on LibriSpeech, AMI, and YODAS, BiRQ consistently outperforms BEST-RQ. The best reported fixed layer differs across configurations, and automatic selection stays concentrated on one layer (Section~\ref{sec: experiments}).
\end{enumerate}
\section{Related Work}


\paragraph{Self-supervised speech recognition}
The earliest approaches to speech SSL used generative models trained with likelihood maximization~\cite{glarner2018full}.
Prediction-based self-supervised learning has recently gained more attention. Early methods exploited the sequential nature of speech, predicting future frames based on past observations~\cite{oord2018representation,schneider2019wav2vec}. 
Recently, random mask-and-predict training, which encourages the model to reconstruct masked portions of the input, has demonstrated strong performance and gained widespread interest~\cite{baevski2019effectiveness,baevski2020wav2vec,hsu2021hubert,chiu2022self}.
One line of work generates pseudo labels on learned continuous representations, requiring either a model architecture with a representation-learning module or external label encoders~\cite{baevski2019effectiveness,schneider2019wav2vec,baevski2020wav2vec,hsu2021hubert,fei2023jepa}.
However, such approaches often introduce additional computational and memory overhead, since training requires either maintaining a separate representation-learning module or an external label encoder, making them less compatible with recent ASR architectures such as the Conformer~\cite{gulati2020conformer}.

\paragraph{BLO for speech tasks}
BLO has been extensively studied in the literature~\cite{bracken1973mathematical}. 
Recent progress in first-order BLO methods includes equilibrium propagation approaches~\cite{zucchet2022beyond} and penalty reformulations~\cite{shen2023penalty,kwon2023penalty}. These first-order methods make BLO feasible for large-scale machine learning problems. Building on this, a growing body of single-loop algorithms further improves scalability and efficiency~\cite{jiang2025beyond,chen2024penalty}.
More recently, BLO has shown its effectiveness in speech-related applications, including unifying SSL with fine-tuning~\cite{zakarias2024bissl,saif2024joint} and sound event detection~\cite{zhang2024automated}.

\paragraph{Differentiable and soft selection}
Replacing a discrete selection with a jointly trained softmax-weighted mixture has been widely applied in deep learning, including soft attention over source positions~\cite{bahdanau2015neural,xu2015show}, routing inputs to discrete experts in Mixture-of-Experts models~\cite{shazeer2017outrageously}, and continuous relaxation of architecture choices in neural architecture search~\cite{liu2019darts}.
In speech SSL, the same technique underlies learned weighted sums over encoder layers used for downstream probing~\cite{yang2021superb,chen2022wavlm}. Concurrently, Gumbel-BEARD~\cite{wang2026gumbel} uses hard Gumbel-Softmax to select the prediction layer for fixed BEST-RQ targets during Whisper adaptation.

This paper builds on BEST-RQ~\cite{chiu2022self}, an efficient SSL method that generates labels via a random-projection quantizer and nearest-neighbor, without requiring a separate representation-learning module or external label encoder. BEST-RQ is flexible, compatible with acoustic encoders of various architectures, e.g., the Conformer~\cite{gulati2020conformer}. While efficient, its performance can be further improved with more sophisticated labeling strategies, such as multiple codebooks~\cite{baevski2020wav2vec} or iterative refinement of learned representations~\cite{xu2020iterative,hsu2021hubert}, which motivates our work. We apply BLO techniques to enhance BEST-RQ by incorporating iterative label refinement. Our proposed method, BiRQ, reuses the first $1$--$k$ layers of a multi-layer acoustic encoder as a label encoder, applying a random quantizer to generate \emph{enhanced pseudo labels} from intermediate representations for the upper-level BLO objective. The original BEST-RQ labels are retained as \emph{anchoring labels} for the lower-level BLO objective, ensuring stability during training. Auto-BiRQ further learns the selection of $k$ jointly with the encoder.

\section{The BiRQ Method}
\label{sec: BiRQ Method}
This section introduces BiRQ, which employs a self-labeling strategy by reusing part of the encoder to generate enhanced targets via a random quantizer, while anchoring targets from the raw input define a bilevel framework, enabling an end-to-end, computation- and memory-efficient SSL training pipeline. 

\subsection{Random projection for pseudo-label generation}
\label{sec: Random-projection Quantizer}
Let $x \in \mathbb{R}^{d_i \times T}$ denote the unmasked normalized input speech sequence from dataset $\mathcal{D}_{\text{tr}}$, where $d_i$ is the feature dimension and $T$ the number of time frames, and let $\theta$ denote the parameters of a $K$-layer encoder. Define $z^{(k)}(\theta;x)=\text{Encoder}_{\theta_{1\ldots k}}(x)\in \mathbb{R}^{d_h\times T}$ as the normalized intermediate representation at layer $k$, where $d_h$ is the hidden dimension. BiRQ introduces two sets of pseudo labels: an anchoring label $y(x)$ generated directly from $x$, and an enhanced label $y^{(k)}(\theta;x)$ generated from $z^{(k)}(\theta;x)$,
which are detailed next.

\paragraph{Generating anchoring label} 
Let $C \in \mathbb{R}^{d_c \times N}$ denote an $N$-entry randomly generated fixed codebook with code entries of dimension $d_c$. Following BEST-RQ~\cite{chiu2022self}, given an input sample $x$, a fixed random projection matrix $P_{\text{anchor}} \in  \mathbb{R}^{d_i \times d_c}$ is applied to $x$:
{
\setlength{\abovedisplayskip}{3pt}
\setlength{\belowdisplayskip}{3pt}
\setlength{\abovedisplayshortskip}{3pt}
\setlength{\belowdisplayshortskip}{3pt}
\begin{align}
    u(x) = P_{\text{anchor}}^\top x \in \mathbb{R}^{d_c \times T}
\end{align}
}
to match the dimension of the codebook.
In this way, for any time frame $t\in[T]$, the discrete anchoring label $[y(x)]_t$ can be generated by nearest-neighbor assignment:
{
\setlength{\abovedisplayskip}{3pt}
\setlength{\belowdisplayskip}{3pt}
\setlength{\abovedisplayshortskip}{3pt}
\setlength{\belowdisplayshortskip}{3pt}
\begin{align}
    [y(x)]_t = \text{OneHot}\Big(\arg\min_{n} \| [u(x)]_t - C_n \|^2, N\Big). \label{eq: onehot}
\end{align}
}
Here, $\text{OneHot}(k, N) \in \{0,1\}^N$ denotes the one-hot vector of length $N$ with a $1$ in the $k$-th position and $0$ elsewhere.

\paragraph{Generating enhanced label} BiRQ treats the first $k$ layers of the acoustic encoder as a label encoder to generate enhanced pseudo labels (Fig.~\ref{fig: auto sel arch}). For now we treat $k$ as a fixed input, a reasonable pilot-study default being $k \approx 0.7K$ (e.g., $k=3$ for a 5-layer encoder, $k=7$ for a 10-layer one), and in Section~\ref{sec: auto layer selection} we remove this choice by learning it automatically.
BiRQ feeds $x$ to the encoder until the $k$-th layer to obtain normalized intermediate representation $z^{(k)}(\theta;x) \in \mathbb{R}^{d_h \times T}$. Then, it similarly adopts a fixed random projection matrix $P_{\text{enhance}} \in  \mathbb{R}^{d_h \times d_c}$ to get
{
\setlength{\abovedisplayskip}{2pt}
\setlength{\belowdisplayskip}{2pt}
\setlength{\abovedisplayshortskip}{2pt}
\setlength{\belowdisplayshortskip}{2pt}
\begin{align}
    u^{(k)}(\theta;x) = P_{\text{enhance}}^\top z^{(k)}(\theta;x) \in \mathbb{R}^{d_c \times T}. \label{eq: intermediate proj}
\end{align}}
Notably, as $u^{(k)}(\theta;x)$ depends on the acoustic encoder model $\theta$, we want to generate labels that are differentiable to allow for future training. To achieve this, we apply Gumbel Softmax~\cite{jang2017categorical} as a differentiable surrogate to the nearest-neighbor principle:
\begin{align}
    [y^{(k)}(\theta;x)]_t 
    = \text{SoftMax} \left(-\frac{\|[u^{(k)}(\theta; x)]_t - C_n \|^2 + v_{t,n}}{\tau}\right),
    \label{eq: softmax}
\end{align}
where, on every forward pass, $q_{t,n}\sim\text{Unif}(0,1)$ is drawn independently for each frame $t$ and code index $n$, $v_{t,n}=-\ln(-\ln(q_{t,n}))$, and $\tau>0$ is a temperature held at $0.5$ for all reported runs.
The operator $\text{SoftMax}(\cdot)$ takes an $N$-dimensional score vector as input and outputs an $N$-dimensional categorical distribution, 
so that $[y^{(k)}(\theta;x)]_t$ serves as a differentiable relaxation of the discrete one-hot label.
Gradients of $F$ pass through $z^{(k)}(\theta;x)$, the projection $P_{\text{enhance}}$, and these Gumbel-softmax labels.

\subsection{Bilevel SSL with anchoring and enhanced labels}
\label{sec: Learning lower-level from anchoring label}

BiRQ adopts a BERT-style~\cite{devlin2019bert} mask-and-predict scheme for SSL training using the two sets of generated labels in Sec.~\ref{sec: Random-projection Quantizer} to construct bilevel objectives.  
Given input $x$, a subset of frames $M \subseteq [T]$ is randomly masked to obtain $\tilde{x}$, i.e., $x[M] = \text{GaussianNoise}(0,0.1)$ following BEST-RQ~\cite{chiu2022self}. The masked sequence $\tilde{x}$ is then passed through the encoder $\theta$, and a linear layer on top of the encoder produces output logits $o(\theta;\tilde{x}) \in \mathbb{R}^{N \times T}$ to match the codebook dimension.  

The cross-entropy loss for any set of pseudo-labels $y$ is defined on the masked positions $M$ as:
{
\setlength{\abovedisplayskip}{3pt}
\setlength{\belowdisplayskip}{3pt}
\setlength{\abovedisplayshortskip}{3pt}
\setlength{\belowdisplayshortskip}{3pt}
\begin{align}
\mathcal{L}_{\text{CE}}(\theta; \tilde{x}, y) = - \sum_{t \in M} [y]_t^\top \log \text{SoftMax}([o(\theta;\tilde{x})]_t)
\end{align}
}
which accommodates both the anchoring labels $y(x)$ (independent of $\theta$) and the enhanced labels $y^{(k)}(\theta;x)$ (dependent on $\theta$).

\paragraph{Lower-level objective} Using the anchoring labels, the lower-level (LL) objective is:
{
\setlength{\abovedisplayskip}{3pt}
\setlength{\belowdisplayskip}{3pt}
\setlength{\abovedisplayshortskip}{3pt}
\setlength{\belowdisplayshortskip}{3pt}
\begin{align}
    G(\theta) := \frac{1}{|\mathcal{D}_{\text{tr}}|} \sum_{x \in \mathcal{D}_{\text{tr}}} 
    \mathcal{L}_{\text{CE}}(\theta; \tilde{x}, y(x)), \label{eq: G theta}
\end{align}}
which corresponds to the standard SSL objective used in BEST-RQ~\cite{chiu2022self}. The LL objective stabilizes training by providing a reliable pseudo-label supervision signal independent of $\theta$.

\paragraph{Upper-level objective}  
The upper-level (UL) objective leverages enhanced pseudo-labels generated from intermediate encoder representations, allowing the model to refine its predictions based on its evolving features:
{
\setlength{\abovedisplayskip}{3pt}
\setlength{\belowdisplayskip}{3pt}
\setlength{\abovedisplayshortskip}{3pt}
\setlength{\belowdisplayshortskip}{3pt}
\begin{align}
    F(\theta) := \frac{1}{|\mathcal{D}_{\text{tr}}|} \sum_{x \in \mathcal{D}_{\text{tr}}} 
    \mathcal{L}_{\text{CE}}(\theta; \tilde{x}, y^{(k)}(\theta; x)). \label{eq: F theta}
\end{align}
}
Because $y^{(k)}(\theta;x)$ is differentiable in $\theta$, the UL objective encourages end-to-end label refinement from representation learning.

\paragraph{Bilevel formulation}  
Combining the LL and UL objectives naturally leads to a simple BLO problem, where we require the lower-level objective to be learned near-optimally
{
\setlength{\abovedisplayskip}{4pt}
\setlength{\belowdisplayskip}{3pt}
\setlength{\abovedisplayshortskip}{3pt}
\setlength{\belowdisplayshortskip}{3pt}
\begin{align}
\min_{\theta \in S_\delta}   F(\theta),
\qquad
S_\delta := \big\{ \vartheta \big| G(\vartheta) - \min_{\theta'} G(\theta') \le \delta \big\}. \label{eq: BLO}
\end{align}
}
Here $S_\delta$ is the set of parameters within $\delta$ of optimal on the anchoring labels. Both levels use the same parameter, so \eqref{eq: BLO} is a simple bilevel problem.

\subsection{Penalty-based single-loop algorithm}
\label{sec: BLO algorithm}

To solve the bilevel optimization problem in \eqref{eq: BLO}, we adopt a penalty-based single-level reformulation~\cite{shen2023penalty,kwon2023penalty}:
{
\setlength{\abovedisplayskip}{4pt}
\setlength{\belowdisplayskip}{3pt}
\setlength{\abovedisplayshortskip}{3pt}
\setlength{\belowdisplayshortskip}{3pt}
\begin{align}
\min_\theta~ w_1 F(\theta) + w_2 \big(G(\theta) - \min_{\theta'} G(\theta') \big), \label{eq: penalty BLO}
\end{align}
}
where $w_2 / w_1$ is called the penalty constant and is usually taken as a large constant, 
and $\min_{\theta'} G(\theta')$ is independent of $\theta$. Training therefore minimizes the weighted sum $w_1 F(\theta)+w_2 G(\theta)$. This formulation optimizes the enhanced-label (UL) objective $F(\theta)$ while keeping the LL objective $G(\theta)$ close to optimal, with the penalty constant $w_2 /w_1$ controlling the LL relaxation $\delta$ in \eqref{eq: BLO}.  
The equivalence between the original bilevel problem \eqref{eq: BLO} and the penalty reformulation \eqref{eq: penalty BLO} holds under mild assumptions~\cite{chen2024penalty}.  
Let $S_0:=\{\theta:G(\theta)=\min_{\theta'}G(\theta')\}$, and let $\partial F(x)$ denote the Clarke subdifferential of $F$ at $x$. A point is $\epsilon$-optimal for \eqref{eq: penalty BLO} when its objective is within $\epsilon$ of the minimum, and $\epsilon$-optimal for \eqref{eq: BLO} when the same holds for $F$ on $S_\delta$ and the lower-level gap is at most $\epsilon$.

\begin{lemma}[Penalty equivalence \cite{chen2024penalty}]
\label{lemma: equivalence of penalty BLO} 
If $\cup_{x \in S_0} \partial F(x)$ is bounded and $G(\theta) - \min_\theta G$ satisfies a Hölderian error bound with exponent $\alpha>1$, then setting $w_2/w_1=\Omega(\delta^{1-\alpha})$ ensures that any $\epsilon$-optimal solution of \eqref{eq: penalty BLO} is also an $\epsilon$-optimal solution of \eqref{eq: BLO}.
\end{lemma}

In our setting, the gradient of $F$ is bounded by the cross-entropy with Softmax outputs, and $G$ is either strongly convex ($\alpha=2$) or admits a local error bound induced by anchoring labels, satisfying Lemma~\ref{lemma: equivalence of penalty BLO}.
After reformulation, the bilevel problem reduces to a single differentiable objective in $\theta$, enabling standard first-order optimization in a single loop and avoiding the nested iterations typical of classical bilevel solvers~\cite{shen2023penalty,kwon2023penalty}.
This extends the standard SSL objective in BEST-RQ~\cite{chiu2022self} by incorporating differentiable enhanced labels, while the near-optimal LL objective provides stable supervision, yielding an efficient end-to-end SSL training pipeline. The BiRQ training procedure is given in Algorithm~\ref{alg:birq}. Section~\ref{sec: auto layer selection} extends it to automatic layer selection (Algorithm~\ref{alg: auto birq}).

\begin{algorithm}[t]
\caption{BiRQ: Bilevel Self-Labeling Random Quantization (fixed layer $k$)}
\label{alg:birq}
\KwIn{Dataset $\mathcal{D}_{\text{tr}}$; encoder $\theta$; codebook $C$; labeling layer $k$; penalty weights $w_1,w_2$; Gumbel temperature $\tau$; learning rate $\eta_\theta$}
\For{each minibatch $x \sim \mathcal{D}_{\text{tr}}$}{
  \tcp{Anchoring labels (lower-level, BEST-RQ style)}
  Project $x$ via $P_{\text{anchor}}$ to get $u(x)$; assign $y(x)$ by nearest-neighbor \eqref{eq: onehot}
  Compute minibatch mean of $\mathcal{L}_{\text{CE}}(\theta;\tilde{x},y(x))$ as an estimate of \eqref{eq: G theta}
  \tcp{Enhanced labels (upper-level, from layer $k$)}
  Extract $z^{(k)}(\theta;x)$ from layer $k$; project to $u^{(k)}(\theta;x)$ via $P_{\text{enhance}}$ \eqref{eq: intermediate proj}
  Form Gumbel-softmax labels $y^{(k)}(\theta;x)$ at temperature $\tau$ \eqref{eq: softmax}
  Compute minibatch mean of $\mathcal{L}_{\text{CE}}(\theta;\tilde{x},y^{(k)}(\theta;x))$ as an estimate of \eqref{eq: F theta}
  \tcp{Single-loop penalty update}
  $\theta \leftarrow \theta - \eta_\theta \left(w_1\,\nabla_\theta F(\theta) + w_2\,\nabla_\theta G(\theta)\right)$
}
\KwOut{Trained encoder $\theta$}
\end{algorithm}

\section{Automatic Layer Selection}
\label{sec: auto layer selection}

The framework of Section~\ref{sec: BiRQ Method} leaves one choice open: the layer $k$ from which the enhanced labels are drawn. Layer-wise analyses of speech SSL models show that different depths encode acoustic-to-lexical information at different granularities~\cite{pasad2021layer}, and downstream probing routinely learns a weighted sum over layers~\cite{yang2021superb,chen2022wavlm}. For self-labeling, the most informative layer depends on encoder depth, the pretraining corpus, and the downstream task. This section learns $k$ jointly with the encoder, using the same single-loop machinery.

\subsection{Layer selection as a three-level problem}
Let $\mathcal{K} \subseteq \{1,\dots,K\}$ be a set of candidate layers and, for each $k\in\mathcal{K}$, let $F^{(k)}(\theta)$ denote the upper-level objective~\eqref{eq: F theta} when the enhanced labels $y^{(k)}(\theta;x)$ are generated from layer $k$. The lower-level objective $G(\theta)$ in~\eqref{eq: G theta} is unchanged, since the anchoring labels do not depend on the labeling layer. We want the layer whose enhanced labels guide learning best while the encoder stays near-optimal on the anchoring labels. This is the nested problem
{\small
\setlength{\abovedisplayskip}{4pt}
\setlength{\belowdisplayskip}{3pt}
\begin{subequations}\label{eq: trilevel}
\begin{align}
&\min_{\theta}  ~  F^{(k)}(\theta) \label{eq: trilevel-a}\\
\text{s.t.} &~ G(\theta) - \min_{\theta'} G(\theta') \le \delta, \label{eq: trilevel-b}\\ 
&k \in \arg\min_{j \in \mathcal{K}} \Big\{ \min_{\theta} F^{(j)}(\theta) ~\text{s.t.}~ G(\theta) - \min_{\theta'} G(\theta') \le \delta \Big\}. \label{eq: trilevel-c}
\end{align}
\end{subequations}
}

\noindent
The structure is genuinely three levels. The innermost level is the lower-level constraint~\eqref{eq: trilevel-b}, which keeps the encoder near-optimal on the stable anchoring labels. The middle level~\eqref{eq: trilevel-a} trains the encoder on the enhanced labels of the chosen layer subject to that constraint, which is the bilevel problem~\eqref{eq: BLO} for a fixed $k$. The outermost level~\eqref{eq: trilevel-c} picks the layer $k$ whose bilevel solution attains the smallest upper-level loss. Solving~\eqref{eq: trilevel} directly requires sweeping all $|\mathcal{K}|$ candidates.

\subsection{A single-loop relaxation}
We collapse~\eqref{eq: trilevel} into one differentiable objective through two reformulations that mirror its levels. First, the penalty reformulation~\eqref{eq: penalty BLO} replaces the inner bilevel, levels~\eqref{eq: trilevel-a}--\eqref{eq: trilevel-b}, by a single penalized loss for each candidate, leaving a problem that still selects discretely over $\mathcal{K}$,
{
\setlength{\abovedisplayskip}{4pt}
\setlength{\belowdisplayskip}{3pt}
\begin{align}
\min_{k \in \mathcal{K}}  \min_{\theta}~  w_1 F^{(k)}(\theta) + w_2 \big(G(\theta) - \textstyle\min_{\theta'} G(\theta')\big), \label{eq: pen select}
\end{align}
}
with penalty ratio $\gamma = w_2/w_1$. Second, we relax the discrete selection $\min_{k\in\mathcal{K}}$ into a continuous one. We introduce selection logits $a \in \mathbb{R}^{|\mathcal{K}|}$ and map them onto the candidate simplex $\Delta_\mathcal{K} = \{ p \in \mathbb{R}^{|\mathcal{K}|}_{\ge 0} : \sum_k p_k = 1\}$ via standard softmax $\sigma$, $[\sigma(a)]_k = e^{a_k}/\sum_{j\in\mathcal{K}} e^{a_j}$. This replaces the constrained search over $p \in \Delta_\mathcal{K}$ with unconstrained training of $a \in \mathbb{R}^{|\mathcal{K}|}$. Weighting the per-layer losses by $\sigma(a)$ gives a single differentiable objective in $(\theta,a)$,
{
\setlength{\abovedisplayskip}{4pt}
\setlength{\belowdisplayskip}{3pt}
\begin{align}
\min_{\theta,\, a}~~  w_1  \sum_{k \in \mathcal{K}} [\sigma(a)]_k \, F^{(k)}(\theta)  +  w_2\, \big(G(\theta) - \textstyle\min_{\theta'} G(\theta')\big). \label{eq: auto penalty}
\end{align}
}
Problem~\eqref{eq: auto penalty} is trained end-to-end by the same first-order single-loop scheme as the fixed-layer method. Each iteration encodes the batch once, forms the enhanced labels and loss $F^{(k)}$ of every candidate layer (Fig.~\ref{fig: auto sel arch}), takes one gradient step on the encoder $\theta$ and one on the selection logits $a$, and keeps the lower-level loss $G$ as the stabilizing anchor. When $|\mathcal{K}|=1$ it reduces exactly to fixed-layer BiRQ in~\eqref{eq: penalty BLO}. For $|\mathcal{K}|>1$ it additionally learns where to label from at the cost of a $|\mathcal{K}|$-dimensional vector $a$ and one projection head per candidate, with no external label encoder and no nested loop. We call this method \emph{Auto-BiRQ} and summarize it in Algorithm~\ref{alg: auto birq}.

\begin{algorithm}[t]
\caption{Auto-BiRQ: automatic layer selection}
\label{alg: auto birq}
\KwIn{Dataset $\mathcal{D}_{\text{tr}}$; encoder $\theta$; codebook $C$; candidate layers $\mathcal{K}$; penalty weights $w_1,w_2$; Gumbel temperature $\tau$; learning rates $\eta_\theta,\eta_a$}
Initialize selection logits: $a \leftarrow \mathbf{0} \in\mathbb{R}^{|\mathcal{K}|}$\tcp*[f]{uniform initial weights $[\sigma(a)]_k = 1/|\mathcal{K}|$}

\For{each minibatch $x \sim \mathcal{D}_{\text{tr}}$}{
  \tcp{Anchoring labels (lower-level)}
  Project $x$ via $P_{\text{anchor}}$ to get $u(x)$; assign $y(x)$ by nearest-neighbor \eqref{eq: onehot}
  Compute minibatch mean of $\mathcal{L}_{\text{CE}}(\theta;\tilde{x},y(x))$ as an estimate of \eqref{eq: G theta}

  \tcp{Enhanced labels per candidate layer (upper-level)}
  \For{each $k \in \mathcal{K}$}{
    Extract $z^{(k)}(\theta;x)$ from layer $k$; project to $u^{(k)}(\theta;x)$ via $P_{\text{enhance}}$ \eqref{eq: intermediate proj}
    Form Gumbel-softmax labels $y^{(k)}(\theta;x)$ at temperature $\tau$ \eqref{eq: softmax}
    Compute minibatch mean of $\mathcal{L}_{\text{CE}}(\theta;\tilde{x},y^{(k)}(\theta;x))$ as an estimate of \eqref{eq: F theta}
  }

  \tcp{Automatic layer selection via softmax weighting}
  Compute weights: $p \leftarrow \sigma(a)$, $[\sigma(a)]_k = e^{a_k}/ \sum_{j}e^{a_j}$
  Weighted upper-level loss: $F_a(\theta) \leftarrow \sum_{k\in\mathcal{K}} p_k \, F^{(k)}(\theta)$

  \tcp{Joint parameter update}
  $\theta \leftarrow \theta - \eta_\theta \left(w_1\,\nabla_\theta F_a(\theta) + w_2\,\nabla_\theta G(\theta)\right)$
  $a \leftarrow a - \eta_a\, w_1\,\nabla_a F_a(\theta)$\tcp*[f]{$\nabla_a F_a = \nabla_a \sigma(a)^{ \top} f(\theta)$}
}
\KwOut{Trained encoder $\theta$; selection weights $\sigma(a)$}
\end{algorithm}

\subsection{Convergence guarantee}
The relaxation is tight in two senses: the soft objective~\eqref{eq: auto penalty} matches the optimal value of the three-level problem~\eqref{eq: trilevel} up to the penalty tolerance, and its selection weights converge to a single layer. Throughout, $\epsilon$-optimality is measured jointly in the upper-level value and the lower-level gap $G(\theta)-\min_{\theta'}G(\theta')$, following~\cite{shen2023penalty,chen2024penalty}.

\begin{theorem}[$\epsilon$-optimality and single-layer convergence]
\label{prop: soft selection}
Suppose the conditions of Lemma~\ref{lemma: equivalence of penalty BLO} hold for every $F^{(k)}$, $k\in\mathcal{K}$, and set $w_2/w_1=\Omega(\delta^{1-\alpha})$. Write $\Delta G(\theta):=G(\theta)-\min_{\theta'}G(\theta')$ and $f(\theta):=(F^{(k)}(\theta))_{k\in\mathcal{K}}$. Then:
\emph{(i) (Equivalence.)} The soft problem~\eqref{eq: auto penalty}, the discrete penalty-selection problem~\eqref{eq: pen select}, and the three-level problem~\eqref{eq: trilevel} share the same optimal value up to $\mathcal{O}(\epsilon)$, and any $\epsilon$-optimal point $(\theta^\star,a^\star)$ of~\eqref{eq: auto penalty} yields a $\theta^\star$ that is $\mathcal{O}(\epsilon)$-optimal for~\eqref{eq: trilevel}.
\emph{(ii) (Convergence to a single layer.)} Fix such a $\theta^\star$ and suppose $\arg\min_{k\in\mathcal{K}}F^{(k)}(\theta^\star)$ is the unique index $k^\star$. The optimal selection weight over the simplex $\Delta_\mathcal{K}$ is the vertex $e_{k^\star}$, while the softmax surrogate approaches but never attains it: the infimum in~\eqref{eq: auto penalty} over the logits $a$ is not attained at any finite $a$, along any minimizing sequence $\sigma(a)\to e_{k^\star}$, and any $\epsilon$-optimal weight places total mass $\mathcal{O}(\epsilon)$ on the layers $k\ne k^\star$. A tie, $F^{(k)}(\theta^\star)=F^{(k')}(\theta^\star)$ for distinct $k,k'$, is non-generic.
\end{theorem}

\begin{proof}
Write $\Phi(\theta,p):=w_1\langle p,f(\theta)\rangle+w_2\,\Delta G(\theta)$ for $p\in\Delta_\mathcal{K}$, let $\phi^{(j)}:=\min\{F^{(j)}(\theta):\Delta G(\theta)\le\delta\}$ be the value of the inner bilevel problem~\eqref{eq: trilevel-a}--\eqref{eq: trilevel-b} for candidate $j$, and let $V^\star:=\min_{j\in\mathcal{K}}\phi^{(j)}$ be the optimal value of~\eqref{eq: trilevel}.

First, evaluated at the vertex $p=e_j$, $\Phi(\theta,e_j)=w_1 F^{(j)}(\theta)+w_2\,\Delta G(\theta)$ is the penalty objective~\eqref{eq: penalty BLO} for layer $j$. By Lemma~\ref{lemma: equivalence of penalty BLO} with $w_2/w_1=\Omega(\delta^{1-\alpha})$, its $\epsilon$-optimal solutions are $\epsilon$-optimal for the inner bilevel problem, and in particular $\min_\theta\Phi(\theta,e_j)=w_1\phi^{(j)}+\mathcal{O}(\epsilon)$, where the hidden constant depends on $w_1,w_2$.

Next, we show that the soft and discrete problems share their value. For fixed $\theta$, the map $p\mapsto\langle p,f(\theta)\rangle$ is linear over the nonempty compact polytope $\Delta_\mathcal{K}$, whose extreme points are exactly the basis vectors $\{e_k\}_{k\in\mathcal{K}}$. By the fundamental theorem of linear programming the minimum is attained at a vertex,
$\min_{p\in\Delta_\mathcal{K}}\langle p,f(\theta)\rangle = \min_{k\in\mathcal{K}} F^{(k)}(\theta)$, attained at $e_{k^\star(\theta)}$ with $k^\star(\theta)\in\arg\min_k F^{(k)}(\theta)$. Hence
\begin{align*}
\min_{\theta,\,p\in\Delta_\mathcal{K}}\Phi(\theta,p)
= & \min_\theta\Big[w_1\min_{k}F^{(k)}(\theta)+w_2\,\Delta G(\theta)\Big]\\
= & \min_{k\in\mathcal{K}}\min_\theta\Phi(\theta,e_k),
\end{align*}
where the last equality uses $\min_\theta\min_k=\min_k\min_\theta$. The right-hand side is exactly the discrete problem~\eqref{eq: pen select}. Combining with the penalty equivalence above, $\min_{\theta,p}\Phi(\theta,p)=w_1\min_j\phi^{(j)}+\mathcal{O}(\epsilon)=w_1 V^\star+\mathcal{O}(\epsilon)$. Thus the simplex-relaxed problem, the discrete problem~\eqref{eq: pen select}, and the three-level problem~\eqref{eq: trilevel} share the same optimal value up to $\mathcal{O}(\epsilon)$.
The implemented objective~\eqref{eq: auto penalty} attains this value only in the limit, since it restricts $p$ to $\sigma(\mathbb{R}^{|\mathcal{K}|})=\mathrm{relint}(\Delta_\mathcal{K})$. As $\mathrm{relint}(\Delta_\mathcal{K})$ is dense in $\Delta_\mathcal{K}$ and $\Phi(\theta,\cdot)$ is continuous,
\begin{align*}
\inf_{a\in\mathbb{R}^{|\mathcal{K}|}}\Phi(\theta,\sigma(a))=& \min_{p\in\Delta_\mathcal{K}}\Phi(\theta,p)\\
=& w_1\min_k F^{(k)}(\theta)+w_2\,\Delta G(\theta),
\end{align*}
so~\eqref{eq: auto penalty} has the same infimal value as~\eqref{eq: pen select}. When $k^\star(\theta)$ is unique the minimizer $e_{k^\star(\theta)}\notin\mathrm{relint}(\Delta_\mathcal{K})$, so the infimum is not attained at any finite $a$. Taking $a_{k^\star}\to+\infty$ with the remaining coordinates fixed gives $\sigma(a)\to e_{k^\star(\theta)}$. Quantitatively,
\begin{align*}
&\langle\sigma(a),f(\theta)\rangle-\min_k F^{(k)}(\theta)\\
=&\sum_{k\ne k^\star}[\sigma(a)]_k\big(F^{(k)}(\theta)-F^{(k^\star)}(\theta)\big)\ge 0,
\end{align*}
so a weight that is $\epsilon/w_1$-optimal in the bracket of~\eqref{eq: auto penalty} forces $\sum_{k\ne k^\star}[\sigma(a)]_k\big(F^{(k)}-F^{(k^\star)}\big)\le\epsilon/w_1$. With positive margin $\min_{k\ne k^\star}(F^{(k)}-F^{(k^\star)})>0$ this bounds the total off-vertex mass by $\mathcal{O}(\epsilon)$.

Combining these facts proves the theorem. Let $(\theta^\star,a^\star)$ be $\epsilon$-optimal for~\eqref{eq: auto penalty}, so $\Phi(\theta^\star,\sigma(a^\star))\le w_1 V^\star+\mathcal{O}(\epsilon)$. Since $\min_k F^{(k)}(\theta^\star)\le\langle\sigma(a^\star),f(\theta^\star)\rangle$, also $w_1\min_k F^{(k)}(\theta^\star)+w_2\,\Delta G(\theta^\star)\le w_1 V^\star+\mathcal{O}(\epsilon)$. The penalty equivalence applied to the active branch $k^\star(\theta^\star)$ shows $\theta^\star$ is $\mathcal{O}(\epsilon)$-optimal for~\eqref{eq: trilevel}, proving (i). The optimal weight over $\Delta_\mathcal{K}$ is the vertex $e_{k^\star}$, while the softmax weight $\sigma(a^\star)$ is $\mathcal{O}(\epsilon)$-close to it and converges to it along any minimizing sequence, proving (ii). The off-vertex bound degrades only when the margin vanishes, i.e.\ $F^{(k)}(\theta^\star)=F^{(k')}(\theta^\star)$ for distinct $k,k'$. Under the randomness of the projections $P_{\text{enhance}}$ and the Gumbel noise this tie occurs with probability zero.
\end{proof}

Theorem~\ref{prop: soft selection} shows that single-loop training on~\eqref{eq: auto penalty} attains the value of the original layer-selection problem up to the penalty tolerance and drives the selection weights toward a single layer at no extra solver cost. In practice $a$ is initialized uniformly and trained jointly with $\theta$, and the weights concentrate on the informative layer on their own, as we show next.
\section{Experiments}

\label{sec: experiments}

\begin{table}[t]
    \centering
    \begin{tabular}{l|c|c}
        \hline \hline
        Method & test-clean & test-other  \\
        \hline \hline
        \multicolumn{3}{c}{\textbf{Main Comparison}} \\
        \hline
        Sup. Baseline (ep=100) & 8.4\% & 24.4\% \\
        BEST-RQ~\cite{chiu2022self} (ep=100) & 7.1\% & 20.5\% \\
        ~~~ + iter. relabeling (ep=100) & 6.3\% & 18.6\% \\
        ~~~ + iter. relabeling$^{2}$ (ep=100) & 6.2\% & 18.7\% \\
        \textbf{BiRQ (k=3, ep=100)} & 6.6\% & 19.1\% \\
        ~~~ \textbf{BiRQ (ep=200)} & \textbf{6.1\%} & \textbf{17.4\%} \\
        ~~~ \textbf{BiRQ (ep=300)} & \textbf{5.9\%} & \textbf{17.2\%} \\
        \hline \hline
        \multicolumn{3}{c}{\textbf{Automatic vs. Fixed Layer Selection (ep=100)}} \\
        \hline
        BiRQ (fixed $k$=2) & 7.4\% & 21.1\% \\
        BiRQ (fixed $k$=4) & 6.4\% & \textbf{17.9\%} \\
        \textbf{BiRQ (Auto-Sel, $\mathcal{K}=\{2,\textbf{3},4\}$)} & \textbf{6.2\%} & 18.9\% \\
        \hline \hline
        \multicolumn{3}{c}{\textbf{Four-codebook Settings}} \\
        \hline
        BiRQ-4CB (ep100, k=3) &\textbf{6.2\% }& \textbf{16.3\%} \\
        \hline \hline
    \end{tabular}

    \caption{WERs of 5-layer 137M Conformer (C1),
    fine-tuned on 100h labeled LibriSpeech data. SSL pretraining of BEST-RQ and BiRQ is on 960h LibriSpeech.
    \textbf{Main comparison:} BiRQ versus the non-SSL supervised-only baseline, BEST-RQ~\cite{chiu2022self},
    and a HuBERT-style iterative labeling refinement variant.
    \textbf{Automatic vs.\ fixed selection:} a sweep over fixed labeling layers $k$ against
    automatic selection (Section~\ref{sec: auto layer selection}) over $\mathcal{K}=\{2,3,4\}$, all at 100 epochs (bold layer index in $\mathcal{K}$: converged Auto-BiRQ layer). 
    \textbf{Four-codebook settings:} multi-codebook configuration. Best results in bold.
    }
    \label{tab:birq_performance}

\end{table}


\paragraph{Datasets} 
We evaluate our method on multiple speech corpora. In one experiment we use the \textbf{LibriSpeech} 
corpus~\cite{panayotov2015librispeech}, with 960 hours of unlabeled audio for SSL pretraining and the 100-hour labeled subset for fine-tuning and evaluation. Evaluation is reported on the official \texttt{test-clean} and \texttt{test-other} splits using word error rate (WER).  In another experiment we use a subset of the \textbf{YODAS} corpus~\cite{li2024yodas}, consisting of 5,000 hours of randomly selected unlabeled conversational audio for SSL. Fine-tuning is performed on the \textbf{AMI} meeting dataset~\cite{carletta2006announcing} using 150-hour labeled data, with WERs reported following \texttt{ami-ihm} / \texttt{ami-sdm} splits.  
All speech signals have a 16 kHz sampling rate. The acoustic features are 80-dimensional log-Mel spectrograms computed using a 25 ms window with a 10 ms shift. This log-Mel frontend matches the setup of BEST-RQ and prior SSL works \cite{cui2024bilevel}, and partially explains the higher WER compared to studies using raw-waveform frontends \cite{baevski2020wav2vec,hsu2021hubert,chiu2022self}.

\paragraph{Self-supervised pretraining} 
We pretrain BEST-RQ~\cite{chiu2022self} baselines and BiRQ using the \textbf{Conformer}~\cite{gulati2020conformer} encoder. We experiment with three configurations: 
(\textbf{C1)} 5-layer, 1024-width, 8-head with attention window of 200 (137M parameters), 
\textbf{(C2)} 10-layer, 768-width, 6-head with full attention (155M parameters), and 
\textbf{(C3)} 10-layer, 1024-width, 8-head with attention window of 200 (275M parameters). For (C1), we also compare with a HuBERT-style multi-stage iterative labeling variant of BEST-RQ (denoted ``+iter. relabeling") where refined pseudo labels are generated offline from the intermediate (3rd) layer representations of a frozen previous BEST-RQ model and used to train the current model for 100 epochs. For fair comparison, all methods are matched by total training epochs: e.g., 100/200/300 epochs for BiRQ correspond to one/two/three stages of iterative relabeling with the same cumulative epochs.

Input acoustic features are log-Mel spectrograms and are downsampled by stacking every two consecutive frames. Span masking is applied by randomly selecting $2\%$ of the total frame length and masking spans of 20 frames (effectively 40 frames due to stacking) \cite{chiu2022self}. For BiRQ, the loss weights are set to $w_1 = 0.1$ and $w_2 = 2.4$, corresponding to a bilevel penalty $\gamma = w_2/w_1=24$ (cf. Lemma~\ref{lemma: equivalence of penalty BLO}).

The 137M and 155M models are trained for 100 epochs with batch sizes of 100 and 64, 
respectively, using the 960-hour LibriSpeech~\cite{panayotov2015librispeech} unlabeled audio dataset. Both models use the AdamW optimizer 
with learning rates of $2\times10^{-4}$ and $1\times10^{-4}$, respectively.  
The 275M model is trained for 100 epochs with batch sizes of 128, 
on the 5,000-hour YODAS speech using a learning rate of $1\times10^{-4}$ under otherwise identical settings.

\paragraph{Supervised fine-tuning} 
The 137M and 155M models are fine-tuned on the 100-hour labeled subset of LibriSpeech, while the 275M model is fine-tuned on the 150-hour labeled speech of the AMI meeting dataset. Fine-tuning is performed using the CTC loss~\cite{graves2006connectionist}. The Adam optimizer is employed with a 10-epoch linear warmup to a peak learning rate of 0.001, held for 10 epochs, followed by 10-epoch annealing with per-epoch decay of rate $\sqrt{2}$. Decoding of LibriSpeech is conducted using the $4$-gram external language model (LM) provided by the LibriSpeech dataset.  Decoding of AMI meetings is conducted using an in-house interpolated 4-gram external LM.

\begin{table}[t]
    \centering
    \begin{tabular}{l|c|c}
        \hline \hline
        Method & test-clean & test-other \\
        \hline \hline
        Sup. Baseline (ep=100) & 7.4\% & 20.5\% \\
        BEST-RQ~\cite{chiu2022self} (ep=100) & 6.8\% & 19.6\% \\
        \textbf{BiRQ (ep=100, k=7)} & \textbf{5.0\%} & \textbf{12.6\%} \\
        \textbf{BiRQ (Auto-Sel, $\mathcal{K}=\{6,7,\textbf{8}\}$)} & 5.1\% & \textbf{12.6\%} \\
        \hline \hline
    \end{tabular}
    
    \caption{WERs of 10-layer 155M Conformer (C2), fine-tuned on 100h labeled LibriSpeech data. SSL pretraining of BEST-RQ and BiRQ is on 960h LibriSpeech. Bold layer index in $\mathcal{K}$: converged Auto-BiRQ layer ($k{=}8$). 
    }
    \label{tab:librispeech_results}
\end{table}

\begin{table}[t]
    \centering
    \begin{tabular}{l|c|c}
        \hline \hline
        Method & ami-ihm & ami-sdm \\
        \hline \hline
        Sup. Baseline (ep=100) & 25.7\% & 47.0\% \\
        BEST-RQ~\cite{chiu2022self} (ep=100) & 18.4\% & 37.2\% \\
        \textbf{BiRQ (ep=100, k=7)} & \textbf{16.3\%} & \textbf{34.0\%} \\
        \textbf{BiRQ (Auto-Sel, $\mathcal{K}=\{5,6,\textbf{7},8\}$)} & \textbf{16.3\%} & 34.4\% \\
        \hline \hline
    \end{tabular}
    
    \caption{WERs of 10-layer 275M Conformer (C3), fine-tuned on 150h labeled AMI Meeting data. SSL pretraining of BEST-RQ and BiRQ is on 5k YODAS. Bold layer index in $\mathcal{K}$: converged Auto-BiRQ layer ($k{=}7$).
    }
    \label{tab:ami_results}
    
\end{table}
\paragraph{137M model results}
Table~\ref{tab:birq_performance} shows the performance of BiRQ compared to supervised baselines, BEST-RQ, and a HuBERT-style multi-stage iterative relabeling variant of BEST-RQ.
Our results demonstrate that BiRQ consistently surpasses the supervised-only baseline, BEST-RQ and its iterative relabeling variant, achieving $5.9\%$ WER on \texttt{test-clean} and $17.2\%$ on \texttt{test-other} after 300 epochs. This indicates that BiRQ attains the benefits of multiple iterative refinements within a single, unified bilevel formulation, while requiring substantially less memory than iterative relabeling. 
In addition, using multiple codebooks (4 vs. 1) further improves performance, confirming the importance of pseudo-label quality and diversity. 

\begin{figure}[t]
    \centering
    \includegraphics[width=0.92\linewidth]{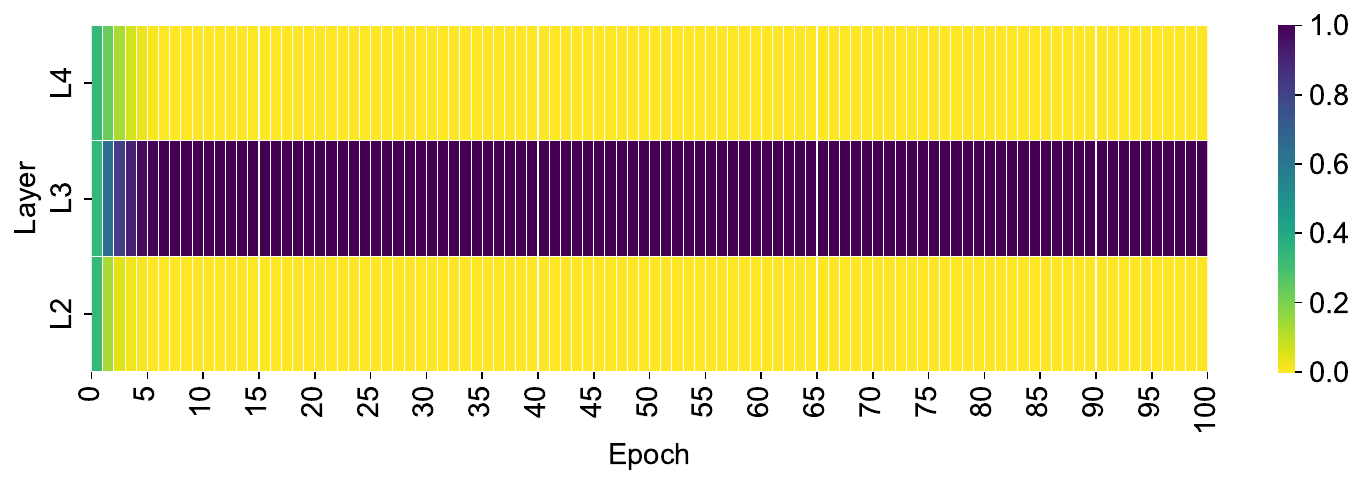}
    \caption{Learned layer-selection weights $\sigma(a)$ over the full pretraining run for the 137M Conformer (candidate layers $\mathcal{K}=\{2,3,4\}$). Starting from a uniform initialization, the weights converge rapidly to a near-one-hot distribution on layer $3$ and remain there throughout training, providing empirical confirmation of Theorem~\ref{prop: soft selection} (convergence to vertex $e_{k^\star}$ of $\Delta_\mathcal{K}$).}
    \label{fig: weight 137M}
\end{figure}

\paragraph{Automatic layer selection}
The middle block of Table~\ref{tab:birq_performance} sweeps the fixed labeling layer over $\mathcal{K}=\{2,3,4\}$ and compares against automatic selection. A \textbf{bold layer index} in $\mathcal{K}$ marks the layer where $[\sigma(a)]_k$ concentrates at the end of pretraining. A poor choice ($k{=}2$) trails the best fixed layer by $1.0\%/3.2\%$ WER, so the layer is a hyperparameter that needs to be set. Automatic selection attains the best \texttt{test-clean} ($6.2\%$) and a near-best \texttt{test-other} ($18.9\%$). The learned weight concentrates on layer $k{=}3$ (bold in $\mathcal{K}$).
Figure~\ref{fig: weight 137M} traces the learned weights $\sigma(a)$ over the full 137M pretraining run. Starting from a uniform initialization, the weights converge rapidly to a near-one-hot distribution on layer $3$ and remain there for the rest of training, providing direct empirical confirmation of Theorem~\ref{prop: soft selection}: training drives $\sigma(a)$ toward the vertex $e_{k^\star}$ of $\Delta_\mathcal{K}$, concentrating on a single layer.

Tables~\ref{tab:librispeech_results} and~\ref{tab:ami_results} carry the same Auto-BiRQ comparison on 10-layer models.
On the 155M LibriSpeech setup ($\mathcal{K}=\{6,7,8\}$), weights concentrate on layer $8$ while the hand-tuned oracle is $k{=}7$. Auto-Sel matches that oracle within $0.1\%$ absolute WER on both \texttt{test-clean} and \texttt{test-other} ($5.1\%/12.6\%$ vs.\ $5.0\%/12.6\%$).
On the 275M setup with $\mathcal{K}=\{5,6,7,8\}$, selection concentrates on $k{=}7$, the same layer used in the fixed-$k$ baseline. Auto-Sel matches on \texttt{ami-ihm} ($16.3\%$) and is within $0.4\%$ on \texttt{ami-sdm} ($34.4\%$ vs.\ $34.0\%$).
Across all three scales, the preferred labeling depth shifts with encoder depth and corpus ($k{\approx}3$ on the 5-layer model, layers $7$--$8$ on the 10-layer models), and the learned weight concentrates on one layer in each run.

\paragraph{Scaling to 155M and 275M}
Table~\ref{tab:librispeech_results} reports results on a thinner but deeper 155M Conformer. BiRQ reduces WERs to $5.0\% / 12.6\%$ from $6.8\% / 19.6\%$ for BEST-RQ, and this setup uses full attention, so architectural capacity and BiRQ compound.
In Table~\ref{tab:ami_results}, scaling to a 275M Conformer pretrained on 5k-hour YODAS lowers \texttt{ami-ihm/-sdm} WERs to $16.3\% / 34.0\%$ from $18.4\% / 37.2\%$ with BEST-RQ.
Auto-BiRQ results for these configurations are discussed above (Tables~\ref{tab:librispeech_results}--\ref{tab:ami_results}).

\paragraph{Memory efficiency}
Denote $T,P$ as the number of input frames and model parameters. 
BEST-RQ requires $\mathcal{O}(Td + P)$ memory for input features, activations, and optimizer states. 
HuBERT-style iterative relabeling introduces an additional label encoder, increasing the memory cost to $\mathcal{O}(Td + 2P)$. 
In contrast, BiRQ adds only a lightweight auxiliary forward pass and projection head, preserving $\mathcal{O}(Td + P)$ complexity. 
Empirically, on the 137M model with batch size 16 on 4$\times$H100 GPUs, BiRQ attains peak/average memory usage of 23.0/18.18GB versus 26.0/18.32GB for iterative relabeling.

\section{Concluding Remarks}

This paper introduces BiRQ, a bilevel self-labeling framework for self-supervised speech representation learning that lets the encoder generate its own differentiable enhanced labels while anchoring on stable raw-input labels. Auto-BiRQ further learns the labeling layer jointly with the encoder through a softmax-weighted, single-loop objective, with a guarantee that a converged point is $\epsilon$-optimal for the original selection problem. Across 137M, 155M, and 275M Conformers on LibriSpeech, AMI, and YODAS, BiRQ consistently improves over BEST-RQ, and the learned selection weights concentrate on one layer. Experiments use a log-Mel frontend and candidate sets $\mathcal{K}$ chosen per encoder depth. Corpora are public and training settings are reported in Section~\ref{sec: experiments}. A natural next step is scaling the framework to larger encoders and richer, multi-codebook label spaces.

\section*{Data Availability}
Pretraining and fine-tuning use public corpora: LibriSpeech, AMI, and YODAS. Training and decoding settings needed to reproduce the reported word error rates are given in Section~\ref{sec: experiments}.

\bibliographystyle{IEEEtran}
\bibliography{refs}

\vfill

\end{document}